\documentclass[shortAfour,sageh,times]{sagej}

\usepackage{moreverb,url}
\usepackage{tikz}
\usetikzlibrary{arrows.meta, positioning, decorations.pathreplacing}
 \usetikzlibrary{calc}
\usepackage[colorlinks,bookmarksopen,bookmarksnumbered,citecolor=red,urlcolor=red]{hyperref}

\newcommand\BibTeX{{\rmfamily B\kern-.05em \textsc{i\kern-.025em b}\kern-.08em
T\kern-.1667em\lower.7ex\hbox{E}\kern-.125emX}}

\usepackage{graphicx}
\usepackage{bm}
\usepackage{caption}
\usepackage{subcaption}

\usepackage{latexsym,natbib,url,hyperref}

\usepackage{xcolor}
\usepackage{amsfonts}
\usepackage{bbm,dsfont}
\usepackage{amsmath}
\usepackage{amsthm}
\usepackage{subcaption}

\usepackage{listings}
\usepackage{graphicx,amsmath,amssymb}
\usepackage{latexsym,url,hyperref}
\usepackage{wrapfig,lipsum,booktabs}
\usepackage{caption,subcaption}
\usepackage{multirow,enumitem}

\usepackage{natbib}

\usepackage{graphicx}
\usepackage{xcolor}

\usepackage{etoolbox}

\makeatletter

\patchcmd{\@maketitle}
  {\begin{minipage}[t]{\textwidth-57.625mm}}
  {\begin{minipage}[t]{\textwidth}}
  {}{\PackageWarning{sagej}{Title width patch failed}}

\patchcmd{\@maketitle}
  {\end{minipage}\hspace{15mm}\begin{minipage}[t]{42.625mm}
   \hbox{}\scriptsize\journalname\\
   \hbox{}\volumenumber(\issuenumber):\startpage--\endpage\\
   \hbox{}\copyright The Author(s) \volumeyear\\
   \hbox{}Reprints and permission:\\
   \hbox{}sagepub.co.uk/journalsPermissions.nav\\
   \hbox{}DOI: 10.1177/ToBeAssigned\\
   \hbox{}www.sagepub.com/\\[2.3pt]
   \hbox{}{\fboxsep 1.5pt\framebox[14mm]{{\normalsize SAGE}}}
   \end{minipage}}
  {\end{minipage}}
  {}{\PackageWarning{sagej}{Journal header patch failed}}

\makeatother

\makeatletter

\let\originalps@title\ps@title
\renewcommand{\ps@title}{%
  \originalps@title
  \let\@oddfoot\@empty
  \let\@evenfoot\@empty
}

\let\originalps@sagepage\ps@sagepage

\renewcommand{\ps@sagepage}{%
  \originalps@sagepage

  \let\@oddfoot\@empty
  \let\@evenfoot\@empty

  \def\@evenhead{%
    \parbox{\textwidth}{%
      \normalsize\sagesf
      \thepage\hfill\mbox{}\\[-6pt]
      \noindent\rule{\textwidth}{0.25pt}%
    }%
  }%
}

\makeatother

\begin{document}

\runninghead{Disanayakage and Dey}

\title{Transmission Network Individual-Level Modeling of Influenza Under Surveillance}


\author{%
Gihani V. W. W. Disanayakage\textsuperscript{1}
and Asim K. Dey\textsuperscript{1*}\\[6pt]
{\normalfont\small
\textsuperscript{1}Texas Tech University, USA}
}


\begin{abstract}

Transmission network individual-level models (TN-ILMs) can be used to capture individual-level heterogeneity in infectious disease transmission and reconstruct plausible person-to-person transmission pathways. However, applying these models to routine surveillance data remains challenging because infection times, transmission sources, detailed contact information, and precise individual locations are often unobserved. Our aim was to apply a Bayesian TN-ILM to reported influenza cases in Connecticut during October 2024 to investigate demographic and spatial heterogeneity in transmission and infer plausible transmission pathways from incomplete surveillance data. We specified candidate models incorporating susceptibility, transmissibility, and removal processes, with age included as an individual-level covariate for susceptibility and transmissibility and gender for removal. We simulated individual locations within reported residence counties and modeled the spatial transmission kernel using pairwise geographical distance, same-county membership, and adjacent-county relationships. We used Markov chain Monte Carlo (MCMC) methods to estimate parameters and infer posterior transmission links. Candidate models were compared using the deviance information criterion (DIC). Posterior estimates indicated stronger evidence of age-related differences in transmissibility than in susceptibility. The inferred transmission network suggested a concentration of plausible links in southwestern Connecticut and potential cross-county connections. Posterior probabilities supported multiple plausible infection sources for some cases.


\end{abstract}

\maketitle

\section{Introduction}

Seasonal influenza remains a major public health concern in the United States, but understanding how infections spread between individuals and across geographic regions remains a challenge. According to the Centers for Disease Control and Prevention (CDC), seasonal influenza caused an estimated $9.4$ million to $51$ million illnesses and 6,300 to 52,000 deaths annually between $2010$ and $2025$. Influenza spreads primarily through respiratory particles released by infected individuals, and its transmission dynamics can be influenced by differences in individual characteristics and patterns of contact. Previous studies have reported age-related variation in influenza transmission~\citep{worby2015relative,lei2024relative}, while sex-related differences in immune responses, disease severity, and vaccine responses have also been reported~\citep{klein2012mechanisms,tadount2024sex,harker2026differences}. 
These findings highlight the importance of accounting for individual-level heterogeneity when modeling influenza transmission. Although routine influenza surveillance includes monitoring influenza-like illnesses, laboratory-confirmed influenza-associated hospitalizations, and influenza-related deaths~\citep{cdc_fluview_surveillance},
such surveillance provides limited information about transmission relationships between reported cases and does not identify who infected whom. Consequently, reconstructing plausible transmission pathways and understanding how individual-level characteristics and geographic relationships contribute to influenza spread remain important epidemiological and statistical challenges.


Recent household-based studies have investigated individual-level variation in influenza transmission, including the roles of age, symptoms, pre-existing immunity, and viral shedding~\citep{zhang2025interplay, sauter2026roles, cox2026influenza, chan2025estimating}. Other studies have examined the spatial and temporal spread of influenza across communities, highlighting the contributions of geographic, demographic, and environmental factors to observed transmission patterns~\citep{couture2026spatiotemporal}. However, the household-based studies considered here primarily investigate transmission within defined contact settings, whereas broader spatial analyses often examine influenza spread at an aggregated geographic level.

A broad class of statistical methods has been developed to investigate infectious disease transmission at the individual level. Bayesian approaches to partially observed stochastic epidemic models provide a framework for estimating unknown model parameters and latent epidemic quantities when complete infection histories are unavailable~\citep{oneill1999bayesian,oneill2002tutorial,jewell2009bayesian}. Individual-level models (ILMs) further allow the infection risk of susceptible individuals to depend on individual-specific characteristics, infectious pressure from other individuals, spatial separation, and other covariate information~\citep{deardon2010inference}. However, incorporating these features into epidemic models can introduce substantial computational challenges, particularly when infection times and other components of the epidemic process are unobserved. To address these challenges, sampling-based likelihood approximations have been developed to reduce computational burden while accounting for uncertainty in infection times~\citep{malik2016parameterizing}, whereas spatial aggregation has been used to reduce the effective population size required for model fitting~\citep{deeth2016spatial}. Related cluster-aggregate-disaggregated approaches further enable models to be fitted using aggregated data while recovering individual-level epidemic quantities~\citep{ward2022computationally}. More recent methodological developments have improved the representation of spatial transmission through flexible nonparametric transmission kernels ~\citep{rahul2024individual} and directional spatial transmission structures~\citep{peitsch2026directional}. Although these approaches have advanced the flexibility and computational efficiency  of individual-level epidemic modeling in different ways, explicitly inferring transmission relationships among infected individuals remains a distinct inferential objective.

To investigate potential transmission relationships, statistical methods have been developed to reconstruct plausible transmission trees and networks representing “who-infected-whom” relationships. These approaches use epidemiological and spatiotemporal information and may incorporate pathogen genomic and contact data to inform transmission reconstruction~\citep{cauchemez2011methods, ypma2011unravelling, morelli2012bayesian, jombart2014bayesian, de2016scotti, campbell2019bayesian,robert2021o2geosocial}. Recent Bayesian approaches have further integrated genomic and temporal information to jointly infer transmission networks and epidemiological parameters~\citep{xu2025bayesian}, while scalable phylodynamic methods have been developed to facilitate transmission-tree inference for larger outbreak datasets~\citep{waddel2025scitree}. More directly related to the present study, transmission-network individual-level models (TN-ILMs) extend the ILM framework by explicitly representing potential transmission sources as latent quantities and jointly inferring transmission relationships, epidemic event times, and model parameters within a Bayesian framework~\citep{angevaare2021inference}. This extension allows inference to move beyond individual-level infection intensities by providing posterior information about plausible transmission networks and uncertainty in potential transmission relationships. The Julia software package \textit{Pathogen.jl} implements TN-ILMs for epidemic simulation, Bayesian inference, and posterior transmission-network reconstruction~\citep{JSSv104i04}. Although TN-ILMs provide a framework for inferring unobserved epidemic quantities, their application to routine seasonal influenza surveillance data remains challenging because infection and removal times, transmission sources, and precise individual locations are generally unavailable.

Motivated by these challenges, we apply a Bayesian TN-ILM to investigate seasonal influenza transmission among reported cases in Connecticut during October 2024. This application jointly examines demographic heterogeneity, spatial transmission relationships, and plausible transmission networks using surveillance data with incomplete epidemic histories and geographic information. We aim to investigate the following questions.

\begin{enumerate}
    \item What are the plausible individual-level transmission pathways among reported seasonal influenza cases in Connecticut?
    \item How are demographic characteristics, such as age and gender, associated with individuals' risk of becoming infected, their ability to transmit infection to others, and the time until they are removed from the infectious state?
    \item How are geographical distance and county-level relationships associated with influenza transmission intensity?
\end{enumerate}



To address these questions, we use a susceptible-infectious-removed (SIR) framework in which infection intensity depends on individual-level susceptibility, the transmissibility of infectious individuals, geographic distance, same-county and adjacent-county relationships, and external infection pressure. The model incorporates age-related effects on susceptibility and transmissibility and a gender-related effect on removal, while Bayesian inference allows estimation of model parameters and reconstruction of plausible transmission relationships.


This paper is structured as follows. In Section~2, we describe the seasonal influenza surveillance data and define the research problem. In Section~3, we introduce the TN-ILM, including the SIR framework, infection and removal intensities, susceptibility, transmissibility and removal functions, and the transmission kernel. Section~4 presents the likelihood function for the partially observed transmission process. Section~5 describes the Bayesian inference procedure, including prior distributions and the MCMC algorithm. In Section~6, we present the application to reported seasonal influenza cases in Connecticut during October 2024, including model comparison, parameter estimates, posterior transmission networks, and model diagnostics. The paper concludes with a discussion in Section~7.

\section{Data}\label{Data}

We obtain influenza case records for Connecticut from disease surveillance data published by the Connecticut Department of Public Health~\citep{CTDPH_website}. The Connecticut Reportable Disease Case List dataset serves as the primary source of influenza case information. Each record in this dataset represents an individual disease case and includes the county of residence and reporting period. The reporting period is recorded as a weekly interval, with a report-week start date and a report-week end date. According to the dataset documentation, the reporting week is determined using either the symptom-onset date or the first-positive-test date. To incorporate demographic characteristics, we supplement the case records with information on gender and age group obtained from related individual-level demographic datasets. These data sources are then combined to construct the final individual-level analytical dataset. For the present analysis, we restrict the data to cases reported during October 2024, representing the beginning of the 2024-2025 influenza season.



The final analytical dataset contains county-level spatial information for each individual, with county of residence serving as the spatial unit. To represent individual locations within each county, we assign each case a synthetic spatial coordinate by sampling a location uniformly within the polygon corresponding to the individual’s county of residence. 

\begin{figure}
    \centering
    \includegraphics[width=0.6\linewidth]{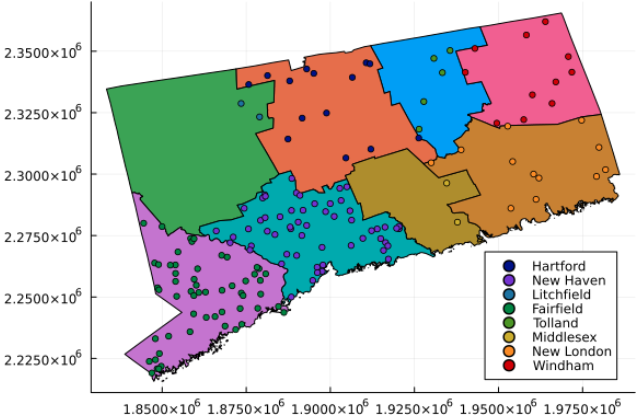}
    \caption{Synthetic individual-level locations of reported influenza cases in Connecticut during October 2024. Each dot represents the synthetic location assigned to one reported case within the corresponding county polygon.} 
    \label{fig:locations_october_2024}
\end{figure}

Figure~\ref{fig:locations_october_2024} visualizes the county-wise spatial distribution of reported influenza cases in Connecticut during October 2024. Each dot represents an individual reported case, with colors indicating the corresponding county of residence. The figure shows that Fairfield and New Haven counties have the highest numbers of reported cases, whereas Middlesex and Litchfield counties have relatively fewer cases.

\section{Methodology}


Population-level models describe infectious disease dynamics at the population level~\citep{kermack1927contribution}. These models are useful for characterizing aggregate patterns of disease spread, comparing disease incidence across regions, and identifying broad spatial and temporal trends. However, they do not explicitly represent transmission processes between specific individuals.

In contrast, individual-level models (ILMs) represent disease transmission processes at the individual level~\citep{deardon2010inference}. These models allow individual disease transmission rates to depend on individual-specific characteristics and the disease states of other individuals in the population~\citep{abed2026spatial, mahsin2022geographically, almutiry2021continuous}. However, standard ILMs typically combine contributions from multiple potential infection sources without explicitly assigning a source to each infection event. Transmission network individual-level models (TN-ILMs) extend this framework by explicitly representing potential sources of infection, allowing inference about which infectious individual may have transmitted the infection to a susceptible individual or whether the infection originated from an external source~\citep{JSSv104i04}.



For each individual \(i=1,\ldots,N\), we denote the observed surveillance data by
$Y_i = (W_i^S, W_i^E, X_i, C_i),$
where \(W_i^S\) and \(W_i^E\) denote the start and end dates of the reporting week, respectively, \(X_i\) denotes the vector of individual-level covariates, including age group and gender, and \(C_i\) denotes the county of residence. True infection time \(T_i^{I}\), removal time \(T_i^{R}\), and source of infection \(z_i\) are not directly observed and are therefore treated as latent quantities.

Given these observed data, our goal is to infer person-to-person plausible influenza transmission pathways using a transmission network individual-level model. We model disease progression within a Susceptible-Infectious-Removed (SIR) framework~\citep{kermack1927contribution}, in which individuals transition from the susceptible state to the infectious state and subsequently to the removed state over time \(t\). We follow the SEIR transmission network individual-level model presented by~\citet{JSSv104i04} and modify it to accommodate an SIR framework to model influenza transmission in Connecticut.

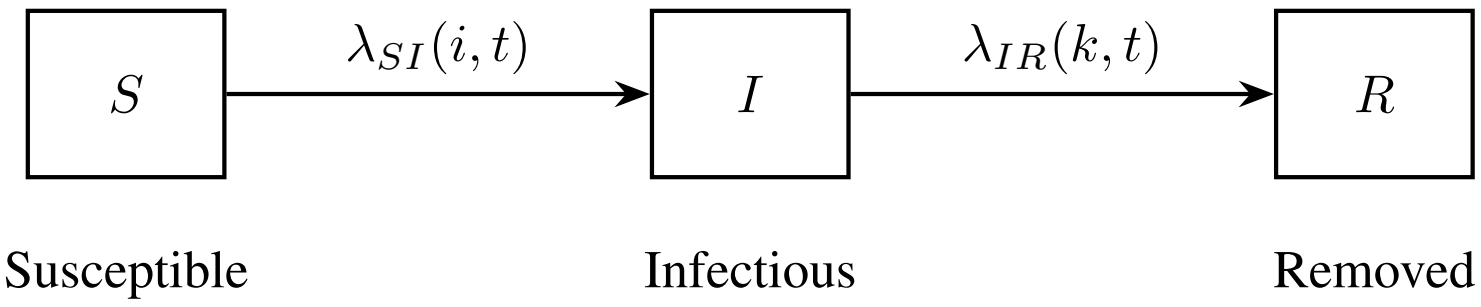
\begin{figure}[ht]
\centering
\begin{tikzpicture}[
    state/.style={draw, rectangle, minimum width=1.3cm, minimum height=1.1cm, thick},
    arrow/.style={->, thick, >=Stealth},
    node distance=2.8cm
]

\node[state] (S) {\(S\)};
\node[state, right=of S] (I) {\(I\)};
\node[state, right=of I] (R) {\(R\)};

\draw[arrow] (S) -- node[above] {$\lambda_{SI}(i, t)$} (I);
\draw[arrow] (I) -- node[above] {$\lambda_{IR}(k, t)$} (R);

\node[below=0.35cm of S] {Susceptible};
\node[below=0.35cm of I] {Infectious};
\node[below=0.35cm of R] {Removed};

\end{tikzpicture}
\caption{SIR transmission process, showing transitions from the susceptible state to the infectious state and from the infectious state to the removed state.} 
\label{fig:SIR_framework}
\end{figure}

Figure~\ref{fig:SIR_framework} illustrates the dynamics of infectious disease transmission of an individual under the SIR framework. The transition from the susceptible to the infectious state is governed by the infection intensity \(\lambda_{SI}(i, t)\), while the transition from the infectious to the removed state is governed by the removal intensity \(\lambda_{IR}(i, t)\). In this framework, the infection intensity accounts for two possible sources of infection, internal transmission from an infectious individual within the observed population, and external transmission from a source not represented among the observed infectious individuals.

\subsection{SIR transmission network individual-level model}

Let \(S\), \(I\), and \(R\) denote the susceptible, infectious, and removed states, respectively. The SIR transmission network individual-level model characterizes disease transmission and progression through three components: susceptibility, which describes the propensity of a susceptible individual to acquire infection; transmissibility, which describes the propensity of an infectious individual to transmit infection; and removal, which governs the transition from the infectious state to the removed state.

For individual \(i=1,\dots, N\), let \(X_r^S(i)\), \(r=1,\ldots,p_S\), denote the \(r\)th covariate in the susceptibility component. Similarly, let \(X_r^T(k)\), \(r=1,\ldots,p_T\), and \(X_r^R(k)\), \(r=1,\ldots,p_R\), denote the covariates in the transmissibility and removal components for individual \(k\), respectively. Here, \(p_S\), \(p_T\), and \(p_R\) denote the number of covariates in the corresponding components. We represent categorical covariates using binary indicator variables taking values $0$ or $1$, with one category treated as the reference group.

Following the individual-level modeling framework of~\citet{deardon2010inference} and its transmission-network extension by~\citet{angevaare2021inference, JSSv104i04}, we formulate an SIR transmission network individual-level model in which infection and removal intensities are characterized by individual-level susceptibility, transmissibility, and removal components, with transmission between individuals further governed by a spatial interaction kernel. For a susceptible individual \(i \in S(t)\) and an infectious individual \(k \in I(t)\), we model the pairwise internal transmission intensity from individual \(k\) to individual \(i\) at time \(t\) as
    
\begin{equation}
\label{eq:internal_transmission_rate}
\lambda^{\mathrm{Int}}_{SI}(i,k,t)
    =
    \Omega_S(i)\Omega_T(k)\kappa(i,k),
\end{equation}


where \(\Omega_S(i)\) is the risk factors associated with susceptible \(i\) (susceptibility), \(\Omega_T(k)\) is the risk factors associated with infectious individual \(k\) (transmissibility), and \(\kappa(i,k)\) is an infection kernel representing risk factors 
involving both the infected and susceptible individuals \(i\) and \(k\).

In addition to infections arising from infectious individuals within the considered population, we incorporate infections originating from external sources. These external infections may arise from unobserved infectious individuals, or transmission sources outside the observed population. For a susceptible individual \(i \in S(t)\) at time \(t\), we model the external transmission intensity as $\lambda^{\mathrm{Ext}}_{SI}(i,t)=\epsilon_i^*,$ 
where \(\epsilon_i^*\) denotes the individual-specific external infection intensity. The total infection intensity for susceptible individual \(i\) is obtained by summing the internal transmission intensities over all infectious individuals in the population and adding the external infection intensity as

\begin{eqnarray}
\label{eq:transmission_rate}
\lambda_{SI}(i,t)
&=&
\lambda^{\mathrm{Ext}}_{SI}(i,t)
+
\sum_{k \in \mathcal{I}(t)}
\lambda^{\mathrm{Int}}_{SI}(i,k,t) \nonumber\\
&=&
\epsilon_i^*
+
\Omega_S(i)
\sum_{k \in \mathcal{I}(t)}
\Omega_T(k)\kappa(i,k).
\end{eqnarray}



We model the transition of an infectious individual \(k \in I(t)\) from the infectious state \(I\) to the removed state \(R\) by the removal intensity as

\begin{equation}
\label{eq:removal_rate}
    \lambda_{IR}(k,t)=\Omega_R(k),
\end{equation}
where \(\Omega_R(k)\) represents the risk factors associated with the removal of the infectious individual \(k\) from the infectious state \(I\).

Within the ILM framework of~\citep{deardon2010inference}, we parameterize the susceptibility \(\Omega_S(i)\), transmissibility \(\Omega_T(k)\), and removal \(\Omega_R(k)\) functions using log-linear functions of individual-level covariates. 
We first define the susceptibility function for \(i \in S(t)\) as
\begin{equation}
    \label{eq:susceptibility_function}
    \Omega_S(i)
    =
    \exp\left(\alpha_0+\sum_{r=1}^{p_S}\alpha_r X_r^S(i)\right),
\end{equation}
where \(\alpha_0\) is the intercept representing the baseline log-susceptibility for an individual in the reference covariate categories and \(\alpha_r\) is the regression coefficient associated with covariate \(X_r^S(i)\) which represent the effect on the log-susceptibility of individual \(i\)~\citet{AMIRI2023100729}.

Similarly, we define the transmissibility function for \(k \in I(t)\) as
\begin{equation}
    \label{eq:transmissibility_function}
    \Omega_T(k)
    =
    \exp\left(\beta_0+\sum_{r=1}^{p_T}\beta_r X_r^T(k)\right),
\end{equation}
where \(\beta_0\) represents the baseline log-transmissibility for an individual in the reference covariate categories and \(\beta_r\) describes the effect of covariate \(X_r^T(k)\) on the log-transmissibility of infectious individual \(k\). 
Finally, we define the removal function as
\begin{equation}
    \label{eq:removal_function}
    \Omega_R(k)
    =    \exp\left(\gamma_0+\sum_{r=1}^{p_R}\gamma_r X_r^R(k)\right),
\end{equation}
where \(\gamma_0\) is the intercept representing the baseline log-removal intensity for an individual in the reference covariate
categories and \(\gamma_r\) represents the effect of covariate \(X_r^R(k)\) on the log-removal at which infectious individual \(k\) leaves the infectious state.


Define \(d_{ik}\) denote the distance between individuals \(i\) and \(k\). We model the infection kernel accounting both geographic distance and county-level connectivity as
\begin{equation}
    \label{eq:transmission_kernel}
    \kappa(i,k)
    =
    \delta d_{ik}^{-\tau}
    +
    \rho \mathbb{I}_{\mathrm{county}}(i,k)
    +
    \vartheta \mathbb{I}_{\mathrm{adj}}(i,k),
\end{equation}
where \(\delta>0\) is a scaling parameter, \(\tau>0\) controls the rate of spatial decay, \(\mathbb{I}_{\mathrm{county}}(i,k)\) equals 1 if individuals \(i\) and \(k\) are associated with the same county and 0 otherwise, and \(\mathbb{I}_{\mathrm{adj}}(i,k)\) equals 1 if their counties are adjacent and 0 otherwise.


    
\section{Likelihood for the SIR-based Transmission Network Individual Level Model}

\subsection{Continuous-Time Event Process}


In a continuous-time SIR TN-ILM, the epidemic evolves as a competing-event process following the stochastic simulation framework of~\citet{gillespie1977exact}, in which the waiting time until the next event is determined by the total event intensity, while the specific event is selected according to its relative intensity. Let \(\Delta_t\) denote the waiting time between the \(t\)-th and \((t+1)\)-th events.


We define the total event intensity at the beginning of the \(t\)-th inter-event period as the sum of the intensities of all possible infection and removal events as
\[
\nu(t)
=
\sum_{i\in S(t)}
\lambda_{SI}(i,t)
+
\sum_{k\in I(t)}
\lambda_{IR}(k,t),
\]
where \(S(t)\) and \(I(t)\) denote the sets of susceptible and infectious individuals at the beginning of the \(t\)-th inter-event period, respectively. 
The waiting time until the next event follows an exponential distribution with rate \(\nu(t)\) as $\Delta_t \sim \mathrm{Exponential}(\nu(t))$.

Conditional on an event occurring, the probability that a specific event occurs next is proportional to its contribution to the total event intensity. Specifically, the probability that a susceptible individual \(i\) is the next to become infectious is
$P(i:S\to I)={\lambda_{SI}(i,t)}/{\nu(t)},$
while the probability that an infectious individual \(k\) is the next to be removed is $P(k:I\to R)={\lambda_{IR}(k,t)}/{\nu(t)}.$ If the selected event is an infection event \(i:S\to I\), then the transmission source is selected from all possible sources, including infectious individuals \(k \in I(t)\) and an external source. 
The corresponding probabilities are given by
\[
\Pr(\mathrm{source}=k \mid i:S\to I)
=
\frac{\lambda^{\mathrm{Int}}_{SI}(i,k,t)}
{\lambda_{SI}(i,t)},
\qquad k\in I(t),
\]
and
\[
\Pr(\mathrm{source}=\mathrm{external}\mid i:S\to I)
=
\frac{\lambda^{\mathrm{Ext}}_{SI}(i,t)}
{\lambda_{SI}(i,t)}.
\]

\subsection{Likelihood}

Let \(\boldsymbol{\theta}=(\boldsymbol{\alpha},\boldsymbol{\beta},\boldsymbol{\gamma},\boldsymbol{\eta},\varepsilon)\) denote the model parameters, where \(\boldsymbol{\alpha}\), \(\boldsymbol{\beta}\), and \(\boldsymbol{\gamma}\) are the susceptibility, transmissibility, and removal parameter vectors, respectively; \(\boldsymbol{\eta}=(\delta,\tau,\rho,\vartheta)\) contains the infection kernel parameters; and \(\varepsilon\) denotes the external-infection parameter.

We define the likelihood of the model parameters \(\boldsymbol{\theta}\) as the product of likelihood contributions from the inter-event time periods indexed by \(t=1,\ldots,T-1\), where \(T\) is the total number of events that have occurred.
\[
L(\boldsymbol{\theta})
=
\prod_{t=1}^{T-1}
\psi^{*}(t)\nu(t)\exp\{-\nu(t)\Delta_t\},
\]
where \(\nu(t)\exp\{-\nu(t)\Delta_t\}\) is the probability density of observing the inter-event waiting time \(\Delta_t\) under an exponential distribution with rate \(\nu(t)\), and \(\psi^{*}(t)\) is the probability of the specific event that occurs at time \(t\). 
Similar to~\cite{JSSv104i04}, we define \(\psi^{*}(t)\) for the SIR TN-ILM as

    \[
        \psi^{*}(t)=\begin{cases}
        \frac{\lambda_{SI}^{Int}(i,k,t)}{\nu(t)}, & \text{if} \ i \in (S(t)\cap I(t+1)) \ \text{by endogenous exposure from individual $k$},\\[2ex]
        \frac{\lambda_{SI}^{Ext}(i,t)}{\nu(t)}, & \text{if} \ i \in (S(t)\cap I(t+1)) \ \text{by exogenous exposure},\\[2ex]
        \frac{\lambda_{IR}(k,t)}{\nu(t)}, & \text{if} \ k \in (I(t)\cap R(t+1)).
        \end{cases}
    \]


\section{Bayesian Inference}

\subsection{MCMC Algorithm}


Posterior inference is performed using a specialized MCMC algorithm that combines Metropolis-Hastings updates with data augmentation for the latent event times and transmission network inference~\citep{metropolis1953equation, hastings1970monte}. The Markov chain is initialized by generating candidate values for the model parameters and latent event times, with the transmission network marginalized during initialization. At each MCMC iteration, latent event times are first updated using a random-walk MH procedure with bounded normal distribution to maintain compatibility with the transmission network. The model parameters are then updated using MH algorithm with multivariate normal distribution, followed by Gibbs sampling of the transmission network, in which transmission sources are sampled from their conditional multinomial distributions. Repeating these updates generates samples from the joint posterior distribution of the latent event times, model parameters, and transmission network.


At iteration \(w\), a proposed parameter vector \(\mathcal{\boldsymbol\theta}'_w\) is accepted with probability,
    \[
        \alpha(\boldsymbol\theta'_w)
        =
        \min\left\{
        1,
        \frac{
        L(\boldsymbol\theta'_w)P(\boldsymbol\theta'_w)
        }{
        L(\boldsymbol\theta_{w-1})P(\boldsymbol\theta_{w-1})
        }
        \right\}.
    \]

where \(L(\boldsymbol{\theta})\) denotes the likelihood and \(P(\boldsymbol{\theta})\) denotes the prior distribution of the model parameters. If the proposal \(\boldsymbol\theta'_w\) is accepted, the chain moves to \(\boldsymbol\theta'_w\). Otherwise, it remains at the previous value \(\boldsymbol\theta_{w-1}\).

\subsection{Prior Distributions}\label{Prior_Distributions}

The unknown parameters in the proposed TN-ILM are grouped into five main components; susceptibility, transmissibility, removal, transmission-kernel, and the external-infection parameters. 


We assign weakly informative normal priors to the baseline susceptibility and transmissibility parameters,
\[
    \alpha_0 \sim N(0,1^2), \qquad
    \beta_0 \sim N(0,0.5^2),
\]
centered at zero. 
Assuming an average influenza infectious period of approximately five days~\citep{CDC_flu_spread}, we center the prior for the baseline log-removal intensity at \(\log(1/5)\) and specify \(
\gamma_0 \sim N\left(\log(1/5),0.5^2\right).
\)

Age-group susceptibility coefficients are assigned relatively diffuse priors, \(\alpha_r \sim N(0,1^2)\), to reflect greater prior uncertainty about age-related effects on influenza susceptibility~\citep{tsang2016household}. The remaining susceptibility covariate effects are assigned \(\alpha_r \sim N(0,0.5^2)\) priors. Similarly, transmissibility covariate effects are assigned 
$\beta_r \sim N(0,0.5^2), \qquad r=1,\ldots,p_T.$


When covariates are included in the removal component, the corresponding removal-rate coefficients are assigned $
\gamma_r \sim N(0,0.5^2), r=1,\ldots,p_R.
$

The external infection parameter, \(\zeta>0\) is assigned a Gamma prior,
$
\zeta \sim \mathrm{Gamma}(2,80),
$
under the shape-rate parameterization, giving a prior mean of \(0.025\) and reflecting an expectation of low external infection intensity. Finally, we assign Gamma priors to the transmission-kernel parameters,

\[
    \delta \sim \mathrm{Gamma}(2,0.5), \quad
    \tau \sim \mathrm{Gamma}(2,1), \quad
    \rho \sim \mathrm{Gamma}(2,0.5), \quad
    \vartheta \sim \mathrm{Gamma}(2,0.5).
\]



\section{Results}~\label{Results}

We apply the proposed TN-ILM to individual-level seasonal influenza cases reported in Connecticut during October 2024, representing the early phase of the influenza season 2024-2025. Age group and gender are included as individual-level covariates to investigate their potential associations with susceptibility, infectiousness, and removal from the state of the disease. This study aims to reconstruct plausible transmission pathways among reported cases and identify how individual-level and spatial factors influence influenza transmission dynamics.

\subsection{Model Specification}

For each individual \(i\), we include the age group and the gender as individual-level demographic covariates, represented by \(X_{i1}\) and \(X_{i2}\), respectively. As both covariates are categorical, they are represented using binary indicator variables ($0$ or $1$), with one category designated as the reference group for each covariate. The Euclidean distance between individuals \(i\) and \(k\) is denoted as \(d_{ik}\). We further define \(I_{\mathrm{county}}(i,k)\) as an indicator equal to 1 if individuals \(i\) and \(k\) are associated with the same county and 0 otherwise. Similarly, \(I_{\mathrm{adj}}(i,k)\) equals 1 if the counties associated with individuals \(i\) and \(k\) are adjacent and 0 otherwise.

To evaluate the role of individual-level heterogeneity in influenza transmission, we consider five candidate TN-ILM specifications that differ in the inclusion of demographic covariates in the susceptibility, transmissibility, and removal components. 
The spatial transmission kernel defined in Eq.~\eqref{eq:transmission_kernel} is retained in all candidate models to account for geographic proximity and county-level connectivity. The five model specifications are described below.\\

\textbf{Model~1:}
\[
\epsilon^{*}(i)=\zeta,\qquad \Omega_S(i)=exp(\alpha
_0+\alpha_1 X_1(i)),\qquad \Omega_T(j)=exp(\beta_0),
\]
\[
\kappa(i,j)=\delta d_{ij}^{-\tau}+\rho\,\mathit{I}_{\text{county}}(i,j)+\vartheta\,\mathit{I}_{\text{adj}}(i,j),
\]
\[
\Omega_R(i)=exp(\gamma_0),
\]

\textbf{Model~2:}
\[
\epsilon^{*}(i)=\zeta,\qquad \Omega_S(i)=exp(\alpha
_0),\qquad \Omega_T(j)=exp(\beta_0+\beta_1 X_1(j)),
\]
\[
\kappa(i,j)=\delta d_{ij}^{-\tau}+\rho\,\mathit{I}_{\text{county}}(i,j)+\vartheta\,\mathit{I}_{\text{adj}}(i,j),
\]
\[
\Omega_R(i)=exp(\gamma_0).
\]

\textbf{Model~3:}
\[
\epsilon^{*}(i)=\zeta,\qquad \Omega_S(i)=exp(\alpha
_0+\alpha_1 X_1(i)),\qquad \Omega_T(j)=exp(\beta_0+\beta_1 X_1(j)),
\]
\[
\kappa(i,j)=\delta d_{ij}^{-\tau}+\rho\,\mathit{I}_{\text{county}}(i,j)+\vartheta\,\mathit{I}_{\text{adj}}(i,j),
\]
\[
\Omega_R(i)=exp(\gamma_0).
\]

\textbf{Model~4:}
\[
\epsilon^{*}(i)=\zeta,\qquad \Omega_S(i)=exp(\alpha
_0+\alpha_1X_1(i)),\qquad \Omega_T(j)=exp(\beta_0+\beta_1 X_1(j)),
\]
\[
\kappa(i,j)=\delta d_{ij}^{-\tau}+\rho\,\mathit{I}_{\text{county}}(i,j)+\vartheta\,\mathit{I}_{\text{adj}}(i,j),
\]
\[
\Omega_R(j)=exp(\gamma_0+\gamma_1 X_2(j)).
\]

\textbf{Model~5:}
\[
\epsilon^{*}(i)=\zeta,\qquad \Omega_S(i)=exp(\alpha
_0+\alpha_1 X_1(i)+\alpha_2X_2(i)),\qquad \Omega_T(j)=exp(\beta_0+\beta_1 X_1(j)),
\]
\[
\kappa(i,j)=\delta d_{ij}^{-\tau}+\rho\,\mathit{I}_{\text{county}}(i,j)+\vartheta\,\mathit{I}_{\text{adj}}(i,j),
\]
\[
\Omega_R(j)=exp(\gamma_0+\gamma_1 X_2(j)).
\]

Here, the vectors \(\boldsymbol{\alpha}\), \(\boldsymbol{\beta}\), and \(\boldsymbol{\gamma}\) represent the regression coefficients associated with the individual-level covariates in the susceptibility, transmissibility, and removal functions, respectively, while \(\alpha_0\), \(\beta_0\), and \(\gamma_0\) are the baseline log-susceptibility, baseline log-transmissibility, and baseline log-removal parameters, respectively. We summarize the five candidate TN-ILM specifications in Table~\ref{tab:candidate_models}. 
Model~1 includes age group only in the susceptibility function, whereas Model~2 includes age group only in the transmissibility function. Model~3 includes age group in both the susceptibility and transmissibility functions. Model~4 extends Model~3 by additionally including gender in the removal function. Model~5 further includes gender in the susceptibility function, while retaining the same removal component as Model~4.

\begin{table*}[!ht]
\small\sf\centering
\caption{Candidate TN-ILM specifications considered for model comparison.\label{tab:candidate_models}}
\begin{tabular}{llll}
\toprule
\textbf{Model} & \textbf{Susceptibility} \(\Omega_S(i)\) & \textbf{Transmissibility} \(\Omega_T(k)\) & \textbf{Removal} \(\Omega_R(k)\)\\
\midrule
\texttt{Model 01} & Intercept+Age & Intercept & Intercept\\
\texttt{Model 02} & Intercept & Intercept+Age & Intercept\\
\texttt{Model 03} & Intercept+Age & Intercept+Age & Intercept\\
\texttt{Model 04} & Intercept+Age & Intercept+Age & Intercept+Gender\\
\texttt{Model 05} & Intercept+Age+Gender & Intercept+Age & Intercept+Gender\\
\bottomrule
\end{tabular}\\
\end{table*}

We assign weakly informative priors to the model parameters as described in Section~\ref{Prior_Distributions} to avoid overly restrictive prior assumptions. We fit all models using Julia with the \textit{Pathogen} library~\citep{JSSv104i04}.


\subsection{Results}

We performed model comparisons using the deviance information criterion (DIC)~\cite{spiegelhalter2002bayesian}, computed from posterior deviance values obtained from the retained MCMC samples. DIC provides an approximate Bayesian model comparison criterion that balances model fit and model complexity, with smaller values indicating a preferred model among the candidate models. Table~\ref{table:models_comp1} presents the DIC values for the five candidate TN-ILMs. Model~4 attained the lowest DIC value among the five candidate models \((2018.45)\), although Model~2 had a very similar DIC value \((2018.80)\). We therefore selected Model~4 for subsequent analysis.


\begin{table}[h]
\small\sf\centering
\caption{Comparison of candidate models based on DIC.\label{table:models_comp1}}
\begin{tabular}{ll}
\toprule
\textbf{Model} & \textbf{DIC}\\
\midrule
\texttt{Model~1} & 2082.006\\
\texttt{Model~2} & 2018.80\\
\texttt{Model~3} & 2036.360\\
\texttt{Model~4} & 2018.45\\
\texttt{Model~5} & 2023.82\\
\bottomrule
\end{tabular}\\[10pt]
\end{table}

\begin{table}[h]
\small\sf\centering
\caption{Posterior parameter estimates for Model~4 with 95\% credible intervals.\label{tab:posterior_summary_oct_2024}}
\begin{tabular}{lccc}
\toprule
\textbf{Component} & \textbf{Parameter} & \textbf{Posterior Mean} & \textbf{95\% Credible Interval}\\
\toprule
\texttt{Susceptibility} (\(\Omega_S(i)\)) & $\alpha_0$ & -4.082 & (-5.393, -2.714)\\
 & $\alpha_{1(age(10-19))}$ & -0.215 & (-1.063, 0.509)\\
  & $\alpha_{1(age(20-59))}$ & 0.238 & (-0.238, 0.716)\\
  & $\alpha_{1(age(60+))}$ & 0.108 & (-0.421, 0.542)\\
\midrule
\texttt{Transmissibility} (\(\Omega_T(k)\)) & $\beta_0$ & -0.967 & (-1.869, -0.169)\\
& $\beta_{1(age(10-19))}$ & 2.153 & (1.400, 2.809)\\
  & $\beta_{1(age(20-59))}$ & -1.419 & (-2.13, -0.771)\\
  & $\beta_{1(age(60+))}$ & -1.125 & (-1.93, -0.357)\\
\midrule
\texttt{Removal} (\(\Omega_R(k)\)) & $\gamma_0$ & -1.547 & (-1.791, -1.299)\\
& $\gamma_{1(gender(female))}$ & -0.016 & (-0.319, 0.288)\\
\midrule
\texttt{Transmission Kernel} (\(\kappa(i,k)\)) & $\delta$ & 0.571 & (0.102, 1.547)\\
& $\tau$ & 0.294 & (0.061, 0.691)\\
& $\rho$ & 0.198 & (0.021, 0.644)\\
& $\vartheta$ & 0.335 & (0.052, 0.947)\\
\midrule
\texttt{External} & $\zeta$ & 0.013 & (0.002, 0.03)\\
\bottomrule
\end{tabular}\\[10pt]
\end{table}



Table~\ref{tab:posterior_summary_oct_2024} presents the posterior means and $95\%$ credible intervals  of the parameters estimated for Model~4. For the susceptibility component, the posterior estimates indicated limited evidence of age-related differences in susceptibility relative to the reference age group. Compared with the reference age group of $0-9$ years, individuals aged $10-19$ years had an estimated susceptibility factor approximately $19\%$ lower (\(\exp(-0.215)=0.807\)), holding the remaining model factors fixed. In contrast, individuals aged $20-59$ and $60$ years or older had estimated susceptibility factors approximately $27\%$ (\(\exp(0.238)=1.269\)) and $11\%$ (\(\exp(0.108)=1.114\)) higher, respectively, relative to the reference group. However, the $95\%$ credible intervals for all three age-group coefficients included zero, indicating insufficient posterior evidence of differences in susceptibility relative to the reference age group.

In contrast to susceptibility, the transmissibility component showed more pronounced age-related differences in the inferred influenza transmission process. Compared with the reference age group of $0-9$ years, infected individuals aged $10-19$ years had an estimated transmissibility factor approximately $8.61$ times that of the reference group (\(\exp(2.153)=8.61\)), with a $95\%$ credible interval for the transmissibility ratio of $(4.06, 16.59)$. Conversely, estimated transmissibility was approximately $76\%$ lower for individuals aged $20-59$ years (\(\exp(-1.419)=0.242\)) and $68\%$ lower for those aged $60$ years or older (\(\exp(-1.125)=0.325\)), relative to the reference group. The $95\%$ credible intervals for all three age-group coefficients excluded zero, indicating posterior evidence of age-related differences in transmissibility. These findings suggest considerable age-related heterogeneity in the modeled transmissibility, with individuals aged 10–19 years exhibiting the highest estimated transmissibility factor among the age groups considered.



The removal component describes the rate at which infectious individuals leave the infectious state. The estimated baseline removal rate for males, the reference group, was approximately $0.213$ per day (\(\exp(-1.547)=0.213\)), corresponding to an expected infectious period of approximately 4.7 days under the assumed exponential removal process. Compared with males, females had an estimated removal rate approximately $1.6\%$ lower (\(\exp(-0.016)=0.984\)). However, the $95\%$ credible interval for the gender coefficient (\(-0.319,0.288\)) included zero, indicating limited posterior evidence of a difference in removal rates between males and females.

The transmission-kernel parameters indicated that geographical distance between susceptible and infectious individuals, as well as whether these individuals resided in the same county or in adjacent counties, contributed to the modeled influenza transmission intensity. The distance-decay parameter had a posterior mean of \(\tau=0.294\), with a \(95\%\) credible interval of \((0.061, 0.691)\). Under the fitted distance-decay function, a twofold increase in geographical distance between individuals corresponds to an approximately \(18\%\) reduction in the distance-related component of transmission intensity (\(2^{-0.294}=0.816\)), suggesting that geographically closer individuals have a greater distance-related contribution to potential influenza transmission. The distance-dependent scaling parameter \(\delta\) had a posterior mean of \(0.571\), with a \(95\%\) credible interval of \((0.102, 1.547)\). This parameter controls the magnitude of the distance-dependent contribution to the transmission kernel, with larger values corresponding to greater contributions at a given geographical distance. In addition, the same-county and adjacent-county parameters had posterior means of \(0.198\) and \(0.335\), with \(95\%\) credible intervals of \((0.021, 0.644)\) and \((0.052, 0.947)\), respectively. These positive estimates indicate additional contributions to the transmission kernel when susceptible and infectious individuals reside in the same county or in adjacent counties, beyond the contribution associated with geographical distance.



The external infection parameter, also known as the spark term, had a posterior mean of 0.013, with a 95\% credible interval of (0.002, 0.030). This parameter represents background infection intensity from sources not captured by the modeled person-to-person transmission process. Based on the marginal posterior probabilities of external-source attribution, the posterior expected number of externally sourced infections was approximately 53.84, corresponding to 33.65\% of the 160 reported cases. Such infections could reflect contact with unobserved infectious individuals, incomplete case ascertainment, or transmission occurring outside the observation period.




\begin{figure}[ht]
     \centering

     \begin{subfigure}[b]{0.5\textwidth}
         \centering
         \includegraphics[width=\textwidth]{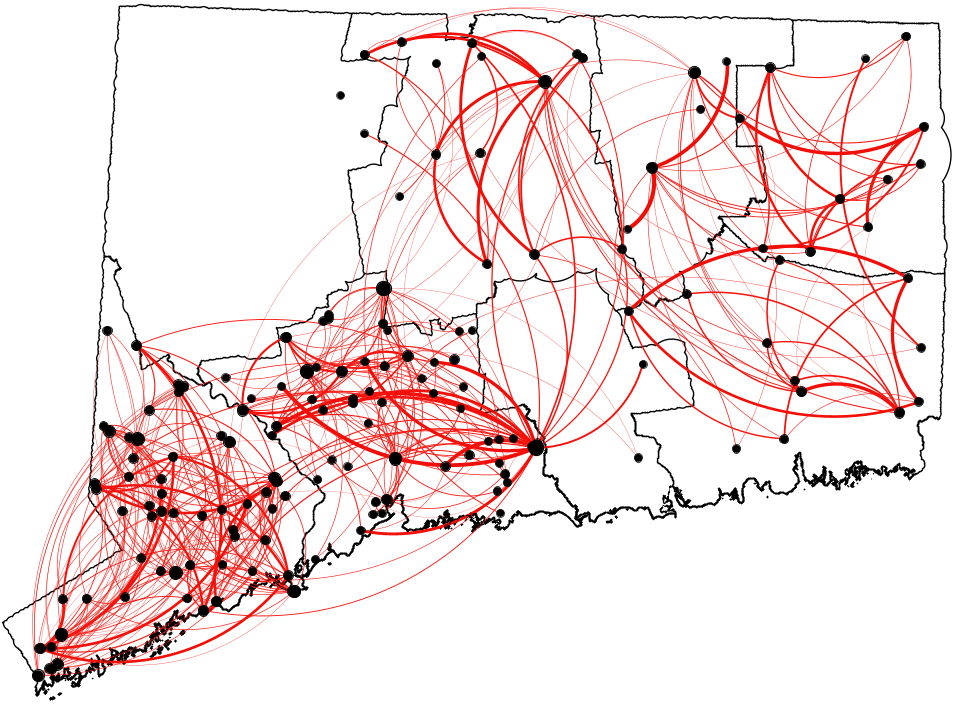}
         \caption{Posterior transmission network.}
         \label{fig:Posterior_TN}
     \end{subfigure}

     \vspace{0.2cm}

     \begin{subfigure}[b]{0.4\textwidth}
         \centering
         \includegraphics[width=\textwidth]{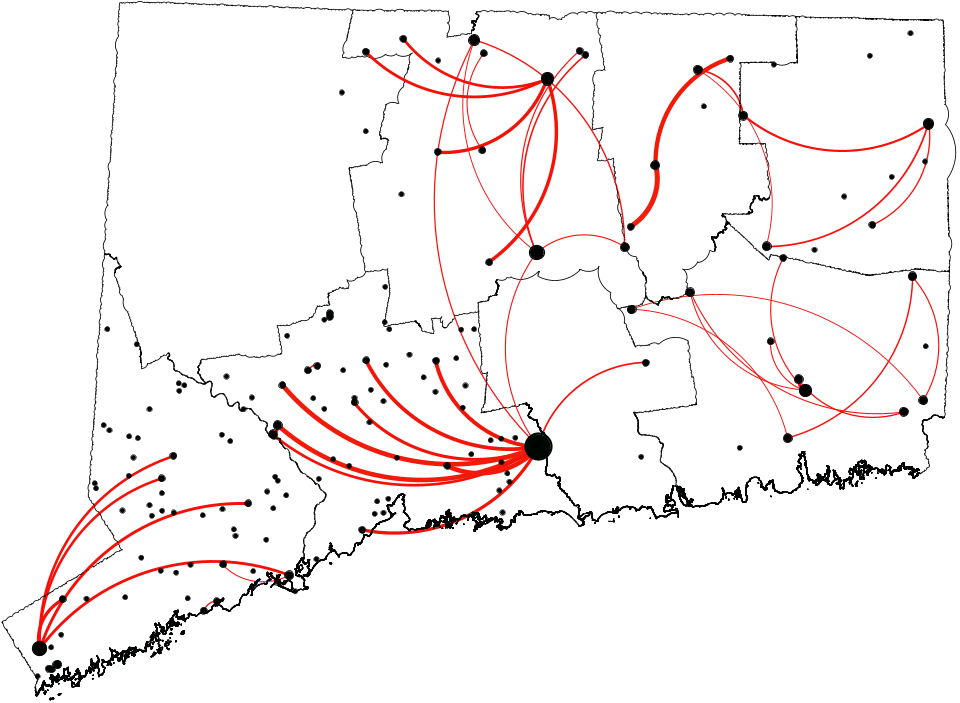}
         \caption{Higher-threshold posterior transmission network.}
         \label{fig:Lower_Bound_Posterior_TN}
     \end{subfigure}
     \hfill
     \begin{subfigure}[b]{0.4\textwidth}
         \centering
         \includegraphics[width=\textwidth]{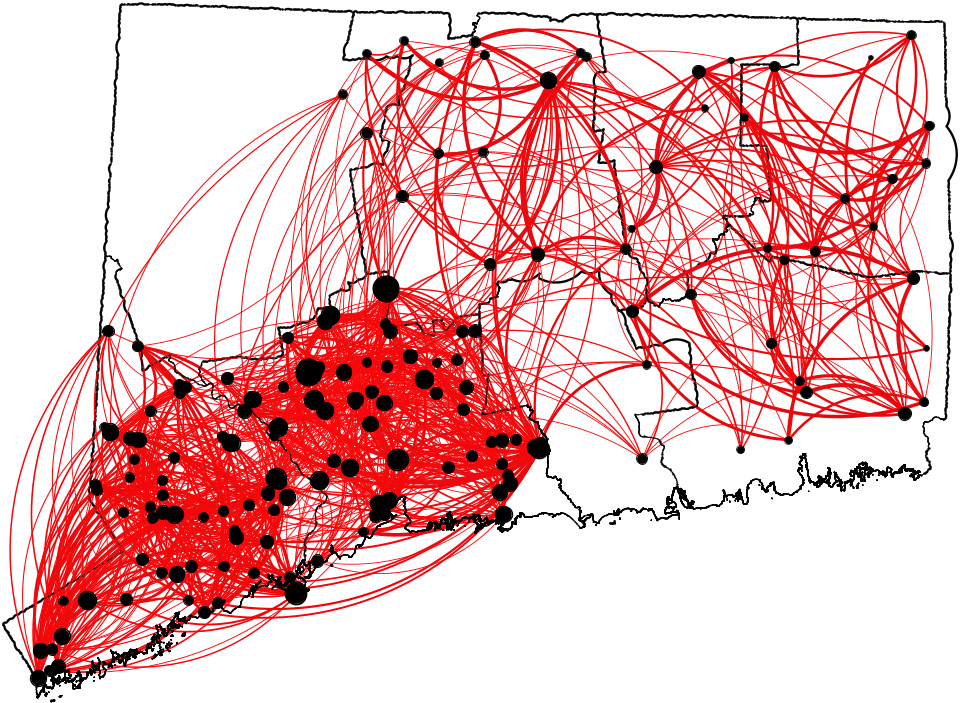}
         \caption{Lower-threshold posterior transmission network.}
         \label{fig:Upper_Bound_Posterior_TN}
     \end{subfigure}
     \caption{Posterior transmission network summaries under Model~4 for the October 2024 Connecticut influenza data. Panel~(a) shows the main posterior transmission network, retaining inferred internal transmission links with posterior probability greater than 0.05. Panel~(b) shows the higher-threshold network, retaining only links with posterior probability greater than 0.10 and highlighting links with greater posterior support. Panel~(c) shows the lower-threshold network, retaining links with posterior probability greater than 0.025 and providing a more inclusive representation of plausible transmission connections.}
    \label{fig:posterior_TN_CT_map_Model_4}
\end{figure}

Figure~\ref{fig:Posterior_TN} illustrates the posterior transmission network of plausible individual-level influenza transmission links between reported cases in Connecticut during October 2024. Each node represents a reported influenza case, positioned at its simulated location within its county of residence, and each edge represents a potential internal transmission relationship between two individuals. Edge thickness reflects the posterior probability of the corresponding transmission link, with thicker edges indicating greater posterior support for a potential transmission relationship.

The network shows regions with numerous inferred connections, suggesting variation in transmission connectivity among reported cases. In particular, a concentration of inferred transmission links was observed in southwestern Connecticut, indicating substantial connectivity among cases in this region. The presence of edges connecting individuals across county boundaries suggests that potential transmission relationships were not restricted to individuals residing within the same county. Several longer-distance connections were also identified in the inferred network, suggesting that plausible transmission relationships extended beyond geographically close individuals. Rather than identifying a single confirmed infection source for each case, the posterior network represents multiple plausible transmission relationships with varying levels of posterior support.

The higher-threshold posterior transmission network (Figure~\ref{fig:Lower_Bound_Posterior_TN}) retains only inferred internal transmission links with posterior probabilities greater than 0.10. This more restrictive threshold produces a sparser network, highlighting transmission relationships with relatively greater posterior support. The resulting network therefore provides a more selective representation of plausible transmission links under the fitted model. In contrast, the lower-threshold posterior transmission network (Figure~\ref{fig:Upper_Bound_Posterior_TN}) includes inferred internal transmission links with posterior probabilities greater than 0.025. This less restrictive threshold produces a denser network, capturing a broader range of plausible transmission relationships, including those with lower posterior support. Comparison of the two probability thresholds illustrates how the structure of the inferred transmission network depends on the edge-inclusion criterion. The higher threshold retains fewer plausible transmission relationships, whereas the lower threshold preserves additional links with weaker posterior support.

\subsection{Properties of the posterior transmission network}

\begin{figure*}[!ht]
    \centering
    \includegraphics[width=0.45\linewidth]{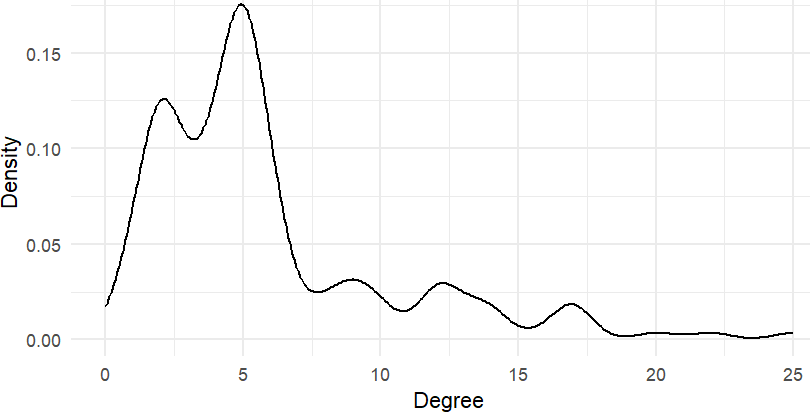}
    \caption{Degree distribution of the posterior transmission network under Model~4 for the October 2024 Connecticut influenza data, retaining inferred internal transmission links with posterior probability greater than $0.05$. The degree represents the number of inferred transmission links connected to each reported case.}
    \label{fig:degree_distribution}
\end{figure*}

Figure~\ref{fig:degree_distribution} shows that the posterior transmission network exhibits a right-skewed degree distribution. Most reported cases have relatively low degrees, indicating that they are connected to only a small number of plausible transmission links. However, a few individuals have substantially higher degrees, indicating that they are connected to a larger number of potential transmission relationships. This pattern suggests heterogeneity in inferred transmission connectivity among reported influenza cases.


Now, we applied modularity-based clustering to identify communities within the inferred posterior transmission network. This approach is widely used to detect community structures in complex networks. Modularity measures the extent to which observed connections within communities exceed those expected under a degree-based  random network model~\cite{girvan2002community, dey2022community}. By maximizing modularity, a network can be partitioned into groups of nodes exhibiting relatively strong internal connectivity. Several algorithms have been developed for modularity optimization, among which the Louvain algorithm is widely used due to its computational efficiency~\cite{blondel2008fast}. The Louvain algorithm initially assigns each node to a separate community and then iteratively improves community assignments by moving nodes between neighboring communities to increase modularity, followed by aggregating the identified communities into larger groups. This procedure is repeated until no further improvement in modularity is achieved. In this study, we applied the Louvain community detection algorithm implemented in Gephi to the posterior transmission network, using posterior transmission-link probabilities as edge weights to identify communities of reported influenza cases exhibiting relatively strong inferred transmission connectivity.

\begin{figure}
    \centering
    \includegraphics[width=0.5\linewidth]{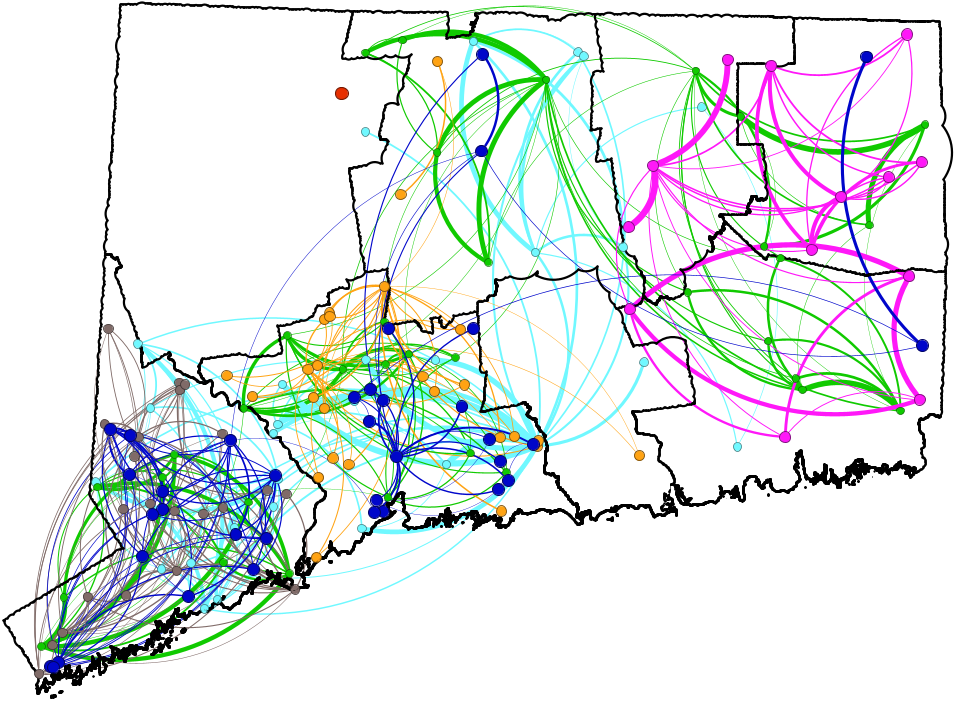}
    \caption{Community structure of the posterior-inferred influenza transmission network.}
    \label{fig:community_detection}
\end{figure}

Figure~\ref{fig:community_detection} illustrates the inferred influenza transmission network, comprising $160$ nodes and $437$ edges distributed across seven connected Communities, including one isolated node. Six Communities contained multiple cases, with sizes ranging from $13$ to $36$ nodes. The largest Community (blue) consisted of $36$ nodes and $87$ edges, followed by the green Community with $34$ nodes and $110$ edges. The cyan, orange, brown, and pink Communities contained $28, 26, 22,$ and $13$ nodes, with $78, 48, 84,$ and $30$ edges, respectively.

Although the blue Community contained the largest number of nodes, the green Community had the highest number of inferred transmission links. The brown Community exhibited the highest average degree, indicating that individuals within this Community had more inferred connections per case, on average. In contrast, the pink Community had the highest edge density, indicating that a greater proportion of possible connections between individuals within this Community were present in the inferred network. These differences suggest heterogeneity in connectivity patterns across the identified Communities, with some Communities exhibiting more densely interconnected structures than others. Additionally, one isolated node was identified, with no retained connections to other cases under the selected probability threshold. Table~\ref{tab:network_components} summarizes the characteristics of each connected Communities, including the number of nodes, number of edges, average degree, and edge density.


\begin{table}[htbp]
\centering
\caption{Structural characteristics of the identified communities in the posterior transmission network.}
\begin{tabular}{lcccc}
\toprule
\textbf{Community} &
\textbf{Nodes} &
\textbf{Edges} &
\textbf{Average Degree} &
\textbf{Density (\%)} \\
\midrule
Blue & 36 & 87  & 4.83 & 13.81 \\
Green  & 34 & 110 & 6.47 & 19.61 \\
Cyan   & 28 & 78  & 5.57 & 20.63 \\
Orange & 26 & 48  & 3.69 & 14.77 \\
Brown  & 22 & 84  & 7.64 & 36.36 \\
Pink   & 13 & 30  & 4.62 & 38.46 \\
Red    & 1  & 0   & 0.00 & --    \\
\bottomrule
\end{tabular}

\vspace{0.2cm}
\begin{minipage}{0.95\textwidth}
\footnotesize
\textit{Note:} Average degree is calculated as $2m/n$,
and edge density as $100 \times 2m/[n(n-1)]$,
where $n$ and $m$ denote the numbers of nodes and edges,
respectively. Density is undefined for an isolated node.
\label{tab:network_components}
\end{minipage}
\end{table}






\newpage
\section{Discussion}

We applied a Bayesian transmission network individual-level model (TN-ILM) to reported seasonal influenza cases in Connecticut during October 2024 to investigate demographic and spatial heterogeneity in the modeled transmission process and to infer plausible person-to-person transmission relationships. Posterior estimates indicated more pronounced age-related differences in transmissibility than in susceptibility, suggesting that age-related heterogeneity was more evident in the modeled transmission contributions of infectious individuals. The transmission-kernel estimates indicated that geographical distance, same-county membership, and adjacent-county relationships contributed to the modeled transmission intensity. The reconstructed posterior networks showed geographical concentrations of plausible transmission links and potential connections across county boundaries, while posterior external-source attribution probabilities suggested that a substantial proportion of reported infections could be attributed to sources not represented by the modeled person-to-person transmission process.

Several limitations of the present application were apparent. First, the analysis was restricted to reported influenza cases, excluding uninfected and unreported individuals. Consequently, incomplete case ascertainment may affect parameter estimation, and the estimated susceptibility and transmissibility parameters should be interpreted within the modeled set of reported cases rather than generalized to the broader population. Second, infection times, removal times, and transmission sources were unobserved, making inference dependent on assumptions about the epidemic process and observation window. Third, individual locations were simulated within reported counties of residence, and the estimated spatial effects may therefore be sensitive to these location assignments. In addition, the visualized network structure depends on the posterior probability thresholds used to select plausible transmission links.


Despite these limitations, the present application illustrates the potential utility of Bayesian TN-ILMs for investigating infectious disease transmission using partially observed surveillance data. By incorporating individual-level characteristics and spatial relationships, the model provides probabilistic information about plausible transmission connections that is not directly available from aggregate case counts. For example, inferred transmission networks could help identify groups of reported cases with relatively high connectivity and examine potential transmission relationships within and across county boundaries. This information may complement conventional influenza surveillance, although further validation would be necessary before using these findings to guide public health interventions.

Future research could extend this analysis in several directions. First, applying the TN-ILM to the complete 2024–2025 influenza season would allow investigation of temporal changes in demographic and spatial transmission patterns. Second, using multiple simulated individual locations or finer-scale geographical data could help assess the sensitivity of posterior inference to location assignments. Third, incorporating additional information, such as vaccination status, prior infection history, contact patterns, mobility, and influenza subtype, could improve the characterization of transmission heterogeneity. Future studies could also examine the effects of incomplete case reporting and assumptions about unobserved epidemic events through simulation studies and sensitivity analyses. Finally, methodological extensions could investigate alternative spatial transmission kernels, more flexible temporal models, and approaches for predicting future transmission risk while accounting for uncertainty in model parameters and latent transmission networks.


\section*{Declarations}
\begin{itemize}
\item Conflict of interest: The authors declare that they have no conflict of interest.
\end{itemize}

\bibliographystyle{SageH}
\bibliography{references}

\end{document}